\documentclass[a4paper,11pt]{article}
\usepackage[authoryear,longnamesfirst]{natbib}

\usepackage{amssymb}
\usepackage{amsmath}
\usepackage{latexsym}
\usepackage{graphicx}

\usepackage{url}
\usepackage{xcolor}
\usepackage{algorithm}
\usepackage{algpseudocode}

\begin{document}

\title{Summertime short-range midlatitude decameter radar echoes and low sporadic E layer}                      

\author{O.I.Berngardt \thanks{ISTP SB RAS,Irkutsk,Russia},
        O.A.Kusonsky, S.A.Grigorieva \thanks{IGF UB RAS,Yekaterinburg, Russia},
        A.D.Mikhailenko \thanks {Irkutsk State University, Irkutsk, Russia}}

\maketitle

\begin{abstract}
This paper presents the results of a joint analysis of observations
of the ionospheric sporadic E-layer during March-October
2024 by two co-located mid-latitude instruments - an Arti ionosonde and
a EKB mid-latitude decameter coherent scatter radar. To describe the intensity
of  the sporadic E-layer bottom side at altitudes 80-100 km,
an index $f_{100}$ was introduced. The analysis showed
that during the period May 15 - June 30, 2024, the intensity of signals
received by the radar at ranges \textless 500 km correlate with
observations of high $f_{100}$ \textgreater 5MHz by ionosonde.

One of the likely explanations for these short-range summertime signals
observed by the radar may be the simultaneous existence of several
mechanisms. At distances up to 300 km, this could be a combination of
groundscatter after refraction in sporadic E-layer and Fresnel reflection from 
sporadic E-layer curved by internal gravity waves. 
At distances from 300 to 500 km, this is scattering on irregularities
formed by gradient-drift instability at altitudes of 90-100 km in
the presence of electron density gradients and a weak electric field
in the bottom side of the sporadic E-layer. The presence of an intense
sporadic layer at these altitudes is a prerequisite for the second
mechanism. This allows us to explain the
summer daytime nature of the effect and its regularity on the SuperDARN
and SECIRA radars by lowering sporadic E-layer height.
So these summertime short-range scattered signals are useful to study 
processes in the sporadic E-layer at heights below 100km with high temporal 
resolution.

\end{abstract}

\section{Introduction}

Decameter coherent scatter radars, such as Super Dual Auroral Radar
Network (SuperDARN) radars \citep{nishitani2019review} and the SECIRA
radars \citep{Berngardt2020-ef}, are widely used to study the ionosphere
and processes of ionosphere-magnetosphere coupling. Operating in the
8-20 MHz frequency range, these radars receives a variety of scattered
signals, including those scattered from different types of ionospheric
irregularities, meteor trails, and the ground or sea surface. The
primary objective of these radars is to study
the dynamics and velocities of ionospheric irregularities to estimate the
electric fields that cause E-cross-B drift in the ionospheric F-layer. This
allows studying the processes in the ionosphere and magnetosphere,
as well as the interaction between them. A well-known problem of these
radars is identification and interpretation of a types of scattered
signals and measuring the vertical velocities of ionospheric irregularities
(i.e., velocity components perpendicular to the sounding direction).
The radars key advantages are the ability to measure horizontal drift
velocities (along the line of sight), wide spatial coverage,
and high temporal resolution. The radar measures the radiowave propagation
delay to the scattering irregularities, a value dependent on the refractive
index of the ionosphere, geolocating the scattering irregularities
requires either the use of empirical models (such as the models of
effective height \citep{ChishamMapping-2008,Thomas_2022}) or ray-tracing
techniques that use the elevation angles measured by the radar and
an ionospheric model.

A standard vertical-sounding ionosonde operates at frequency range
1-15 MHz and provides information on the ionosphere above its location,
including electron density profiles as a function of altitude, the
presence of regular (E, F1, F2) and sporadic layers, and the occurrence
of scattering from small-scale irregularities. A well-known problem
of the ionosondes is the difficulty in separating and interpreting
different signal modes and reconstructing the electron density profile
from an ionogram. The advantage of ionosondes is their ability to
estimate the vertical profile of the ionosphere and the high precision
of effective reflection height (range) estimates.

Joint observations of the ionosphere by ionosondes and coherent scatter
radars are an effective method for studying dynamic processes in the
ionosphere. The ionosonde is able to determine the altitude profile
of the electron density at one geographical point over a wide range
of sounding frequencies, while the coherent scatter radar provides
a wide spatial coverage and high temporal resolution at a fixed sounding
frequency. This makes it possible to do a detailed diagnostics of
the ionosphere and make more confident conclusions about the causes
of the observed effects in the ionosphere.

The aim of this paper is to study the characteristics of signals
backscattered at short ranges to the coherent scatter radar (less
than 500 km) and to compare them with observations of the lower part
of the E-layer obtained by the ionosonde. In the study we
use the data from an ionosonde operated by the Y.P. Bulashevich Institute of Geophysics
of the Ural Branch of the Russian Academy of Sciences (IGF UB RAS)
\citep{Arti_DANILOV2025} and the EKB SECIRA coherent scatter radar,
operated by the Institute of Solar-Terrestrial Physics of the Siberian
Branch of the Russian Academy of Sciences (ISTP SB RAS) \citep{Berngardt2020-ef}.
Both instruments are located close to one another at the Arti Observatory
of the IGF UB RAS (56.5N, 58.5E).

\section{Experimental observations}

\subsection{Radar data}

The EKB coherent scatter radar, operated by ISTP SB RAS, 
is the first decameter coherent scatter radar of Russian
SECIRA network\citep{Berngardt2020-ef}. It was developed following
the standards of the international Super Dual Auroral Radar Network
(SuperDARN)\citep{nishitani2019review}. The radar is located at the
Arti geophysical observatory of IGF UB RAS. Since
December 2012 the radar operates in regular mode.

The EKB radar is a monostatic system based on the CUTLASS radar (UK)\citep{Lester_2004},
which has software modifications to use more powerful sounding sequences.
Its operates at frequency range of 8-20 MHz to use ionospheric refraction
for extending the studied ranges. The radar’s average
transmitted power is approximately 500-600W. The radar antenna system
is the phased array composed from two linear arrays: a primary transmit-receive
array of 16 antennas and a secondary (interferometric) receive array
of 4 antennas, used to determine the elevation angle of received radiowaves.
The total size of the antenna array is about 230x60 meters.
The radar field of view is about 50 degrees in azimuth and its maximum
operational range is 4500 km, enabling to monitor an area of approximately
1 million square kilometers with spatial resolution 45 km by range.
The radar azimuthal beamwidth ranges from 3 to 6 degrees depending
on the operating frequency. In its standard operating mode, the temporal
resolution is 1-2 minutes. In this mode, the radar scans its entire
field of view across 16 selected directions (beams) - from an azimuth
of -2 degrees (beam 0) to +50 degrees (beam 15) relative to geographic
north, with the time of continuous operation on the each beam 4-8
seconds. During the experiment, the radar operated at two frequencies,
close to 10.8 and 12.2 MHz (hereinafter referred to as 10 and 12 MHz
channels). 

The basis of our study is an analysis of the measured backscattered
signal power (P0) as a function of range. Traditionally, the researchers
study autocorrelation functions of the received signal, which are
processed using the standard FITACF algorithm to derive geophysical
parameters: the Doppler velocities of ionospheric irregularities (V)
and the spectral width (W) of the received signals, related with the
lifetimes of the scattering irregularities. In this paper, we study
only the directly measured signal power (P0) as a function fo radar range 
in order to increase
the amount of data available for analysis and to avoid potential issues
coming from inaccuracies of the standard FITACF processing algorithm.

\begin{figure}
\includegraphics[scale=0.4]{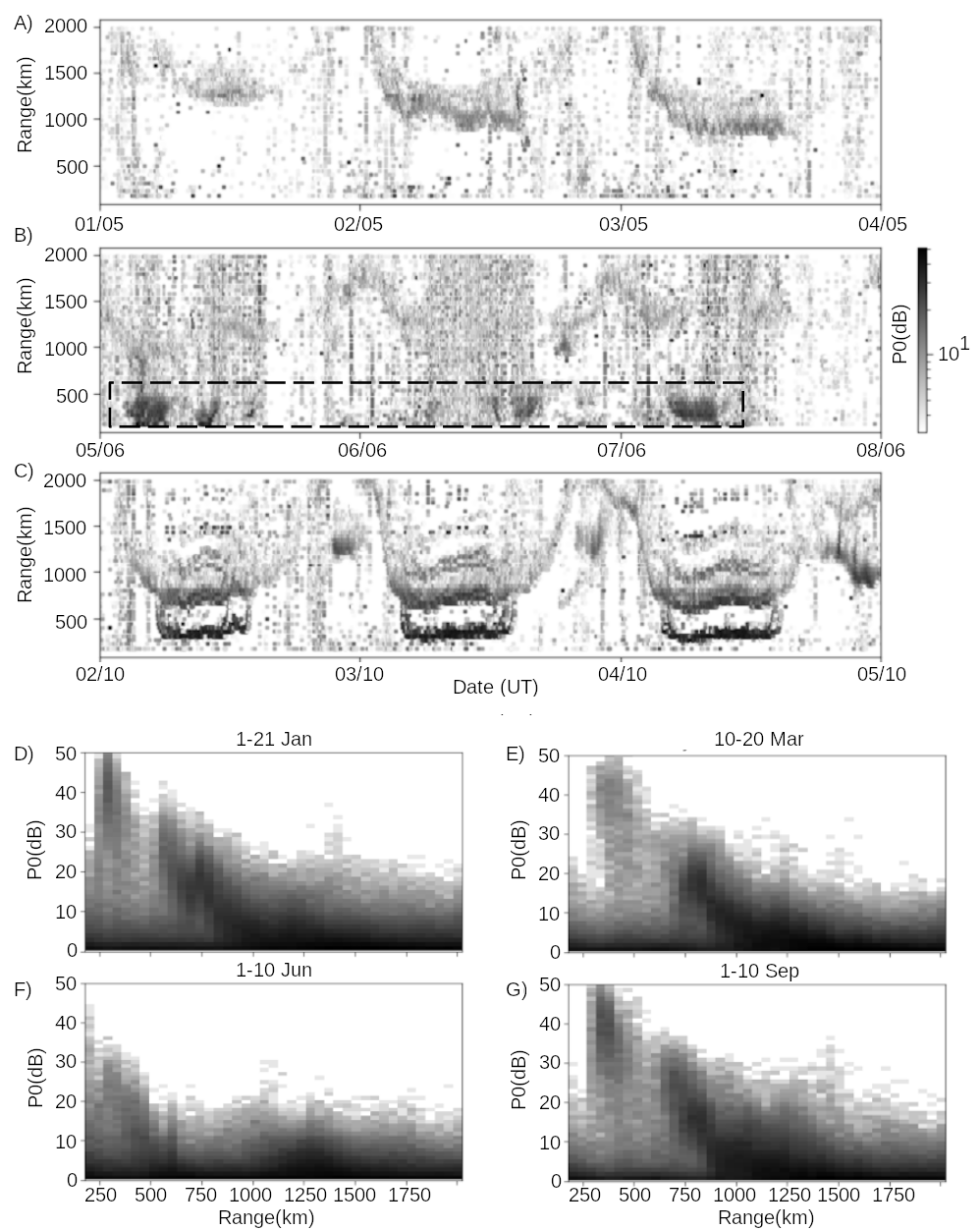}

\caption{A-C) - Examples of EKB radar data for different seasons: spring
(A), summer (B), and autumn (C), as a function of range and time at
beam 7 and sounding frequency 10 MHz. The effect studied in this paper
is highlighted as dashed region. D-G) - Scattered signal power (P0)
distribution as a function of range for different seasons, at the
same beam and operating frequency.}
\label{fig:EKB-P0}
\end{figure}

Fig.\ref{fig:EKB-P0}A-C show an example of the spatiotemporal dynamics
of backscattered power measured by the EKB radar during different
seasons - spring, summer, and autumn, as a function of range and time.
For this illustration we used beam 7 at 10 MHz frequency. As seen
in Fig.\ref{fig:EKB-P0}B, during the summer the radar observes strong
backscatter at short ranges (\textless 500 km). This phenomenon covers
a wide spatial region and masks signals from higher ranges (\textgreater 1000
km), which are clearly observable during other seasons and produced
by scattering from ionospheric field-aligned irregularities and from
ground surface after ionospheric refraction. The effect is regularly
observed in the summer at various frequencies by many radars, is believed
to be associated with the sporadic E-layer \citep{Kunduri2023-yq},
and is the primary focus of our research below.

Fig.\ref{fig:EKB-P0}D-G show the distribution of signal power P0
depending on the range up to ranges of 2000 km over different seasons
at sounding frequency 10 MHz at beam 7. The figure shows a characteristic
decrease in signal power with distance, apparently associated with
the geometric divergence of the radio wave. It should be noted that
the decrease of the power with the distance in the summer is a completely
different from other seasons: at short ranges (180-500km) it weakly
depends on the range, and at long ranges it decreases sharply.
Such summer signals are regularly observed on radars. Typically, these
signals are characterized by a wide range of measured velocities and
a wide range of signal arrival angles \citep{Thomas_2022}, which does
not allow them to be unambiguously interpreted. Traditionally, signals
at these distances are considered either scattered by E-layer irregularities
(1-hop E), or signals scattered on the ground surface with refraction
in the E-layer (1/2-hop E) \citep{ChishamMapping-2008,Thomas_2022}.

The interpretation and explanation of backscattered signals at short
ranges (up to 500 km) from a radar remains a complex problem, far
from being fully resolved \citep{nishitani2019review}. At mid-latitudes,
the signals can contain backscatter from meteor trails \citep{Andre_meteor_Superdarn_1997},
polar mesospheric echoes \citep{Ogawa_2002}, FAIR/HAIR echoes \citep{MilanHAIR-2004,Ponomarenko_NRE_2016,StMauriceHAIR-2019},
E-region backscatter, or signals refracted by the E-layer and subsequently
scattered by ground surface irregularities \citep{ChishamMapping-2008,Thomas_2022}.
At higher-latitudes, or during intense geomagnetic disturbances, other
types of backscatter may also occur \citep{Kunduri_BKS2024storm_2025}.
Strong, continuous signals at these ranges is frequently observed
at the mid-latitude EKB radar and other radars \citep{Kunduri2023-yq}
during the summer. The signals often mask signals from greater distances,
thereby limiting the radar's capacity to study the ionosphere at long
ranges. Consequently, the study and interpretation of these signals
have both practical and theoretical significance.

\subsection{Ionosonde data}

In this study we use data from the "256 Sverdlovsk (Arti)"
ionosonde, located at the Arti geophysical laboratory-observatory
\citep{Arti_DANILOV2025}. The ionosonde has 15 minutes temporal resolution, 
and later in the paper will be referred to as "Arti ionosonde".

We analyse ionograms measured between March and October
2024 when the ionosonde operated in a regular mode. The ionograms are processed
at 30-minute intervals. A decline in the quality of observations before
March 2024 and after October 2024 due to technical issues of the ionosonde
limits the 2024 analysis to this specific spring-summer-autumn
period.

\begin{figure}
\includegraphics[scale=0.22]{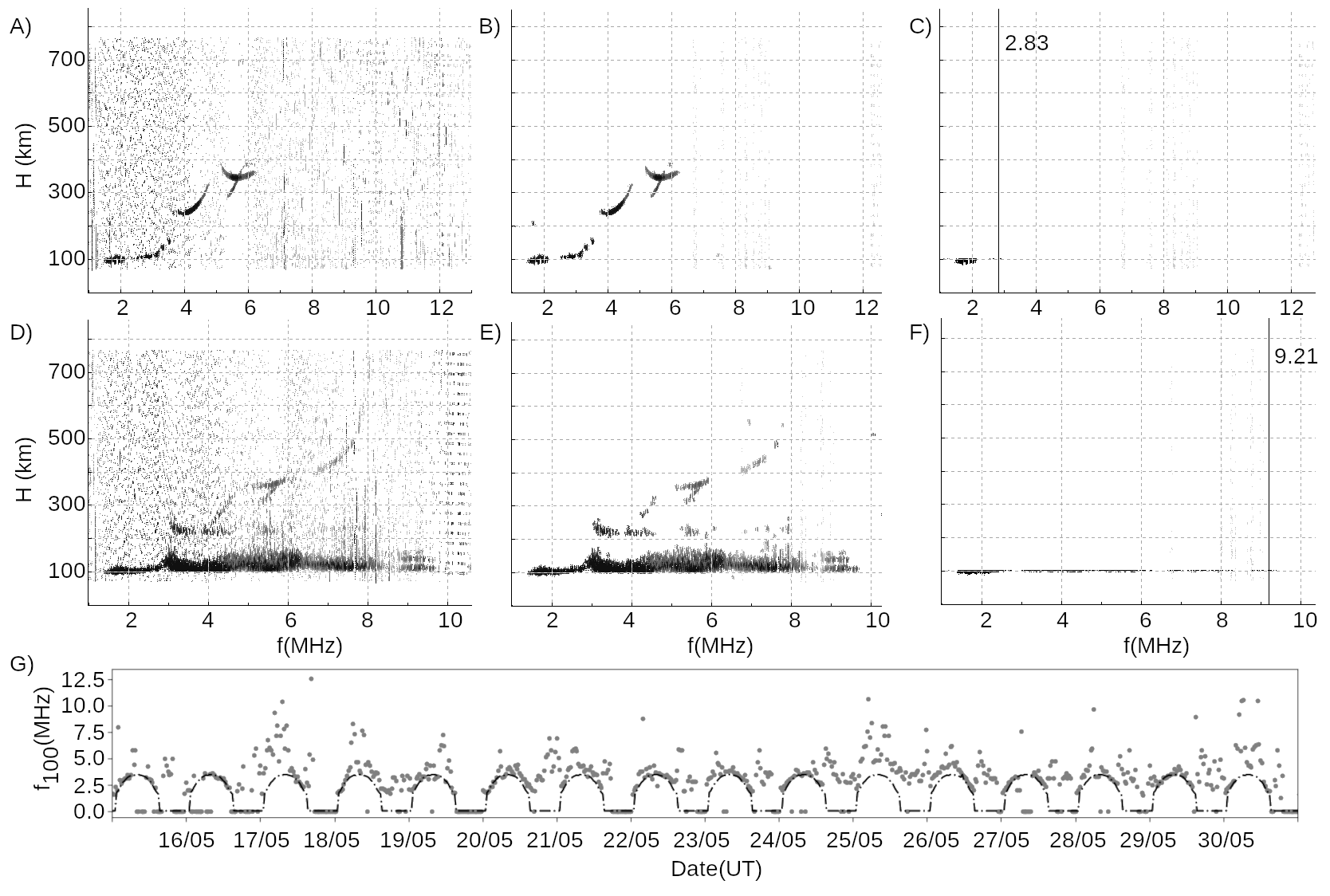}

\caption{A-F) - Example of ionosonde data processing for calculating
$f_{100}$ over the 80-100 km altitude range. A, D) - Raw ionograms;
B, E) - Ionograms with noise removed; C, F) - Ionograms limited to
the specified altitude range, with the determined $f_{100}$ indicated
by a vertical line. G) - Example of the variation of $f_{100}$ within
the 80-100 km altitude range. The dashed line represents the median
diurnal variation of $f_{100}$ from March to October 2024, while
the dots represent experimental observations.}
\label{fig:IonoProcessing}
\end{figure}

Ionograms represent the dependence of the intensity of the received
signal on the sounding frequency and effective height
(group delay of the signal). An examples of measured ionograms are shown
in Fig.\ref{fig:IonoProcessing}A,D. The ionogram range quantization step was
2.5 km, the frequency quantization step was 20 kHz.

For further analysis, we studied the characteristics of the lower part
of the E layer, extracted from ionograms, corresponding to
the altitude region of 80-100 km. Layer E is essential for the formation
of gradient-drift \citep{Woodman_GDI_1991} instabilities, 
two-stream \citep{BAHCIVAN2013_FB}
instabilities, and in the presence of the sporadic E layer - Kelvin-Helmholtz
instabilities \citep{BERNHARDT2002}. Therefore a joint study of
ionosonde data at these altitudes and radar data is of interest. In
addition, the lower part of the sporadic layer E is characteristic
of a poorly studied effect - a layer formed by the photoionization
of the mesospheric layer of metal atoms (metal atom photoionization,
MAP), most often observed in the summer at lower altitudes \citep{Haldoupis_metallic_2023}.

The main stages of ionogram processing to obtain the parameters of
the E-layer bottom side studied in the paper are shown in Fig.\ref{fig:IonoProcessing}A-F
and implement the following algorithm:
\begin{itemize}
\item Extracting significant points. The coordinates of all points with
a significant amplitude (above the average noise level) were extracted
from the ionogram. Such initial ionograms are shown in Fig.\ref{fig:IonoProcessing}A,D.
\item Removing interference signals from the radar. Since the ionosonde
is located near the radar, interference signals sometimes observed
by the ionosonde at the radar’s operating frequencies. This significantly
distorts the results of the subsequent algorithm. Therefore, the data
points within a 200 kHz band centered on the radar’s operating frequencies
were removed from the ionogram at all ranges.
\item Removing noise data. The ionograms contain noise in the form of isolated
points or small groups of points with sizes of about 2-3 quantization steps
along each of the axes. Therefore, noise removal was performed using
the DBSCAN\citep{DBSCAN_2017} algorithm - points whose distance to
their nearest neighbors according to the Euclidean norm exceeded 2.5
quantization steps were considered noise (isolated points). In addition, groups
with a size of less than 12 points were considered as noise too. The result
of removing noise from the ionogram is shown in Fig.\ref{fig:IonoProcessing}B,E.
\item Selection of the altitude range for analysis. In our subsequent analysis,
we focused on the lower part of the E-layer ( 80-100 km ranges). An
example of how this range is selected based on range (virtual height)
is shown in Fig.\ref{fig:IonoProcessing}C,F. It should be noted that
this virtual height range may contain reflections from both the sporadic
E-layer (Es) and the regular E-layer - the algorithm we describe cannot
distinguish between them.
\item Determination of parameters of the found regions. For further analysis,
we studied the maximum layer frequency within a specified range of
virtual heights - referred to hereafter as $f_{100}$ index. This value
represents the maximum of two critical frequencies: the critical frequency
of the E-layer and the maximum frequency of the sporadic E-layer ($E_{s}$)
within the 80-100 km altitude range. The measured $f_{100}$ is defined
as the frequency range that contains 99\% of all significant data
points from these altitudes (i.e. 0.99 quantile). In \citep{Haldoupis_metallic_2023},
the authors employed the concept of the maximum frequency of a metallic-ion
layer ($fo\mu E_{s}$), which is calculated by taking the critical
frequency of the sporadic E-layer ($foE_{s}$) and subtracting the
contribution of the E-layer as estimated by the International Reference
Ionosphere (IRI) model. In our work, we measure a close parameter
directly, by restricting our analysis to reflection heights 80-100
km.
\end{itemize}
The processing procedure is illustrated in Fig.\ref{fig:IonoProcessing}A-F.
Fig.\ref{fig:IonoProcessing}G shows the final results for $f_{100}$
observations at altitudes of 80-100 km over the period of May 15-30,
2024, along with the median variation of $f_{100}$ calculated over
the period from March to October 2024. As can be seen from the figure,
the median provides a satisfactory description of the diurnal pattern;
its amplitude generally does not exceed 4 MHz, and its temporal variation
appears to be connected with the diurnal behavior of the E-layer,
which is, in turn, driven by solar ionization. The experimental data
shows irregular spikes in the critical frequency, with amplitudes
ranging from 5 to 12 MHz. We attribute these to the observations of a
strong sporadic E-layer at 80-100 km altitudes.

\section{Comparative data analysis}

\subsection{Seasonal dependence of P0 and $f_{100}$ }

\begin{figure}
\includegraphics[scale=0.6]{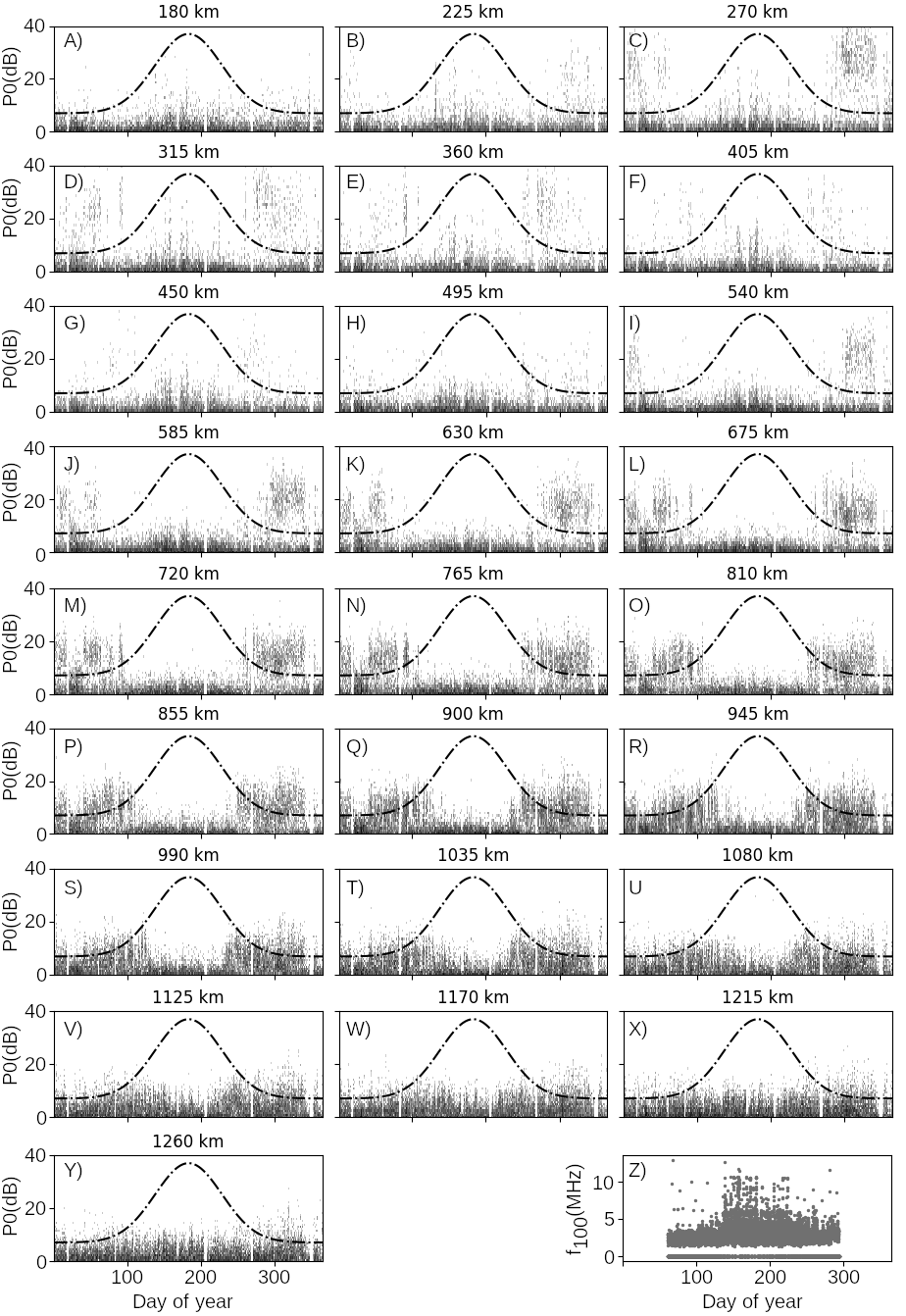}

\caption{A-Y) Seasonal distribution of EKB radar received power (P0) at different
ranges. Beam 7, frequency 10 MHz. The dotted line shows the approximate
dynamics of $f_{100}$. Z) Seasonal distribution of $f_{100}$ measured by Arti
ionosonde.}
\label{fig:p0-fmax-cmp}
\end{figure}

Due to the obvious dependence of the signal characteristics on the
radar range, as well as on the radar beam number (radiation azimuth),
the radar data analysis was carried out separately for each radar
range and for each azimuth. Fig.\ref{fig:p0-fmax-cmp}A-Y shows the
seasonal distribution of power $P0$ at various ranges at beam 7 and
sounding frequency 10MHz, and its comparison with the seasonal distribution
of $f_{100}$ obtained from the ionosonde (Fig.\ref{fig:p0-fmax-cmp}Z).

It can be seen from Fig.\ref{fig:p0-fmax-cmp}A-Y that radar received
signal power increases during the summer months compared to the spring
and autumn periods. The figure shows that intense signals are observed
at ranges of up to approximately 600 km during the period from day
120 to day 250 of the year (May-September). At greater ranges such
signals are difficult to detect due to stronger scattering from other
types of irregularities during the winter, spring, and autumn seasons.
This allows to conclude that the intensity of scattering from irregularities
at shorter ranges is lower than that at greater ranges, where the
main scattered mechanisms are well known: scattering from field-aligned
F-layer irregularities and scattering from the ground surface after
refraction in the ionosphere. So let us study the summertime observations.

\subsection{Summertime observations}

\begin{figure}
\includegraphics[scale=0.30]{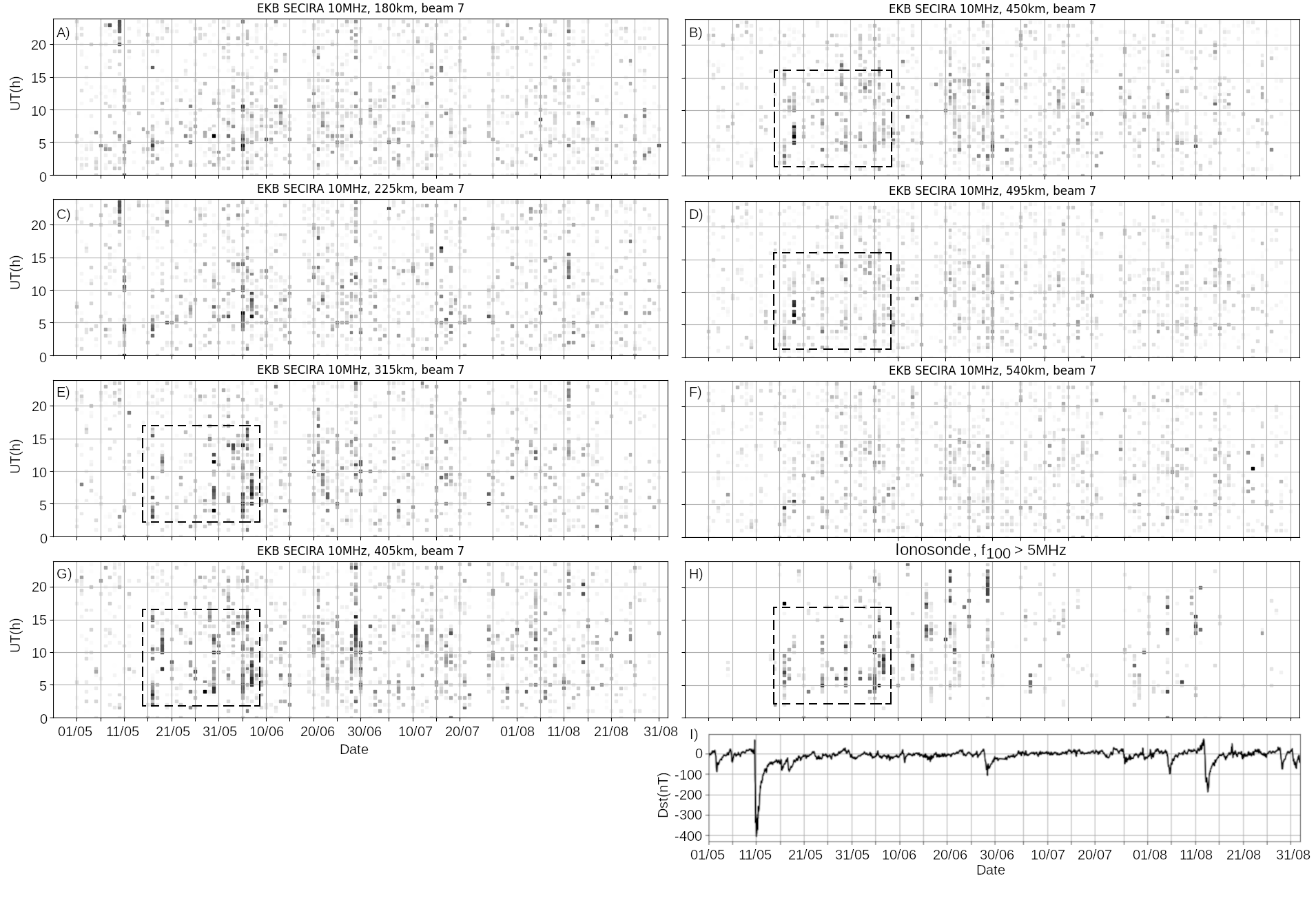}

\caption{Seasonal-diurnal distribution of signal power $P0$ at short ranges
(up to 540 km) from the EKB radar (A-G) for sounding frequency 10
MHz, and the critical frequency of the bottom side sporadic layer $f_{100}$
(H). The region of interest is outlined with a dashed line. LST =
UT + 4. Colors represent the amplitudes of the measured values - P0
and $f_{100}$, respectively. Darker colors correspond to higher values.
I) The Dst index during the studied period.}
\label{fig:time_season_cmp}
\end{figure}

Fig.\ref{fig:time_season_cmp} shows the seasonal-diurnal distribution
of signal power at short ranges (up to 550 km) from the EKB radar,
and the critical frequency of the sporadic layer at Arti ionosonde.
The figure shows that sometimes these parameters demonstrates similar
behavior within the 200-500 km range. A clear correspondence between
the temporal variations in the sporadic layer, as observed by an ionosonde
and the EKB radar, can be found from May 17 to June 7, 2024. This
interval is highlighted with a dashed line in the Fig.\ref{fig:time_season_cmp}.
As seen in Fig.\ref{fig:time_season_cmp}, this phenomenon starts
one week after the intense storm of May 10-11, 2024. However, the
analysis of the Dst index (Fig.\ref{fig:time_season_cmp}I) shows that
during this period Dst values have been small, so the strong correlation
between the radar and ionosonde data during May 17 - June 7 do not
appear to be directly connected to that storm. A similar effect has
been also observed at 12MHz frequency. It should be noted that, during
this storm, the mid-latitude BKS SuperDARN radar detected significant
scattering at short ranges \citep{Kunduri_BKS2024storm_2025}. However,
for now there are no detailed studies covering the entire mentioned period
(spring-summer 2024) by using SuperDARN radars.

It should be noted that, according to the traditional effective height
models used for SuperDARN radars \citep{ChishamMapping-2008,Thomas_2022},
received signals at these ranges typically correspond to scattering
from the E-layer irregularities or scattering from the ground surface
after refraction in the E-layer.

\begin{figure}
\includegraphics[scale=0.5]{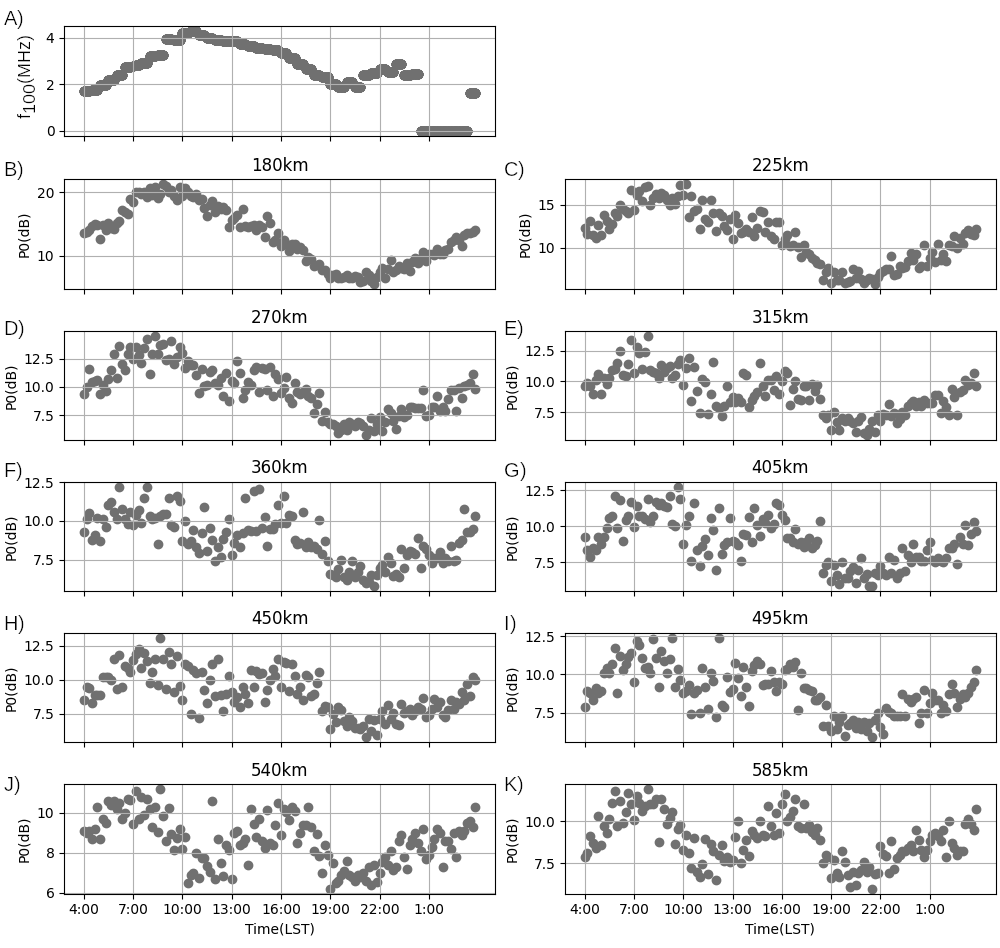}

\caption{Diurnal dynamics of the median of scattered signal power $P0$ at
the EKB radar at different ranges northwest to the radar and of $f_{100}$
at the Arti ionosonde. Medians calculated over May-June 2024.}

\label{fig:median}
\end{figure}

Fig.\ref{fig:median} shows the median diurnal behavior of the received
signal power (as measured by the radar) and the $f_{100}$ index
(from the ionosonde) for May-June 2024. It can be seen from the
figure that, at short ranges (up to 300 km), the median daytime variation
of $P0$ closely follows the median variation of the 
$f_{100}$ having a maximum around 10:00 LST and a local minimum around
19:30 LST. The moments of peaks and troughs at radar and ionosonde
differs by up to an hour. The maximum power decreases significantly
with distance, dropping from 22 dB to 12 dB. At ranges above 300 km,
the median pattern of $P0$ changes significantly, becoming a bipeak
one, with one peak around 07:00 LST and another peak around 16:00
LST. The minima occur near 12:00 LST and near 19:30 LST.

The moment of the daytime maximum correlates well with observational
statistics of the sporadic layer in the vicinity of the Hokkaido radar
\citep{Yakymenko2015-hx}. A nighttime maximum occurring around 22
LST is also observed in \citep{Yakymenko2015-hx}, but it is less intensive.
Thus, during periods when the bottom side of E-layer intensifies,
the power of the radar signals scattered at short ranges as observed
by the EKB radar demonstrates a similar dynamics, 
but with a slight temporal offset: the
peak in signal power $P0$ precedes the peak in $f_{100}$
by approximately one hour. During the nighttime hours, from 23 LST
to 03 LST, the bottom side E-layer is not detected by the ionosonde,
yet the signal power at the radar still demonstrates its periodic
behavior.

Thus, the maximum median of frequency $f_{100}$ did not exceed 4.2
MHz during this period, and the median variation of radar scattered
power $P0$ at short ranges (up to 300 km) demonstrates a strong correlation
with median $f_{100}$ during the daytime. At greater ranges and during
the nighttime, this correlation disappeared.

Let us now consider the dynamics of the irregular component of the
sporadic layer that exceeds the median values. In our analysis, we
will focus on events in which the $f_{100}$ exceeded
5 MHz, which corresponds to the most intense low-altitude sporadic
layers, with $f_{100}$ significantly exceeding
their median value. In this case $f_{100}$ can be interpreted as maximum 
plasma frequency of sporadic E-layer at heights 80-100km.

\begin{figure}
\includegraphics[scale=0.4]{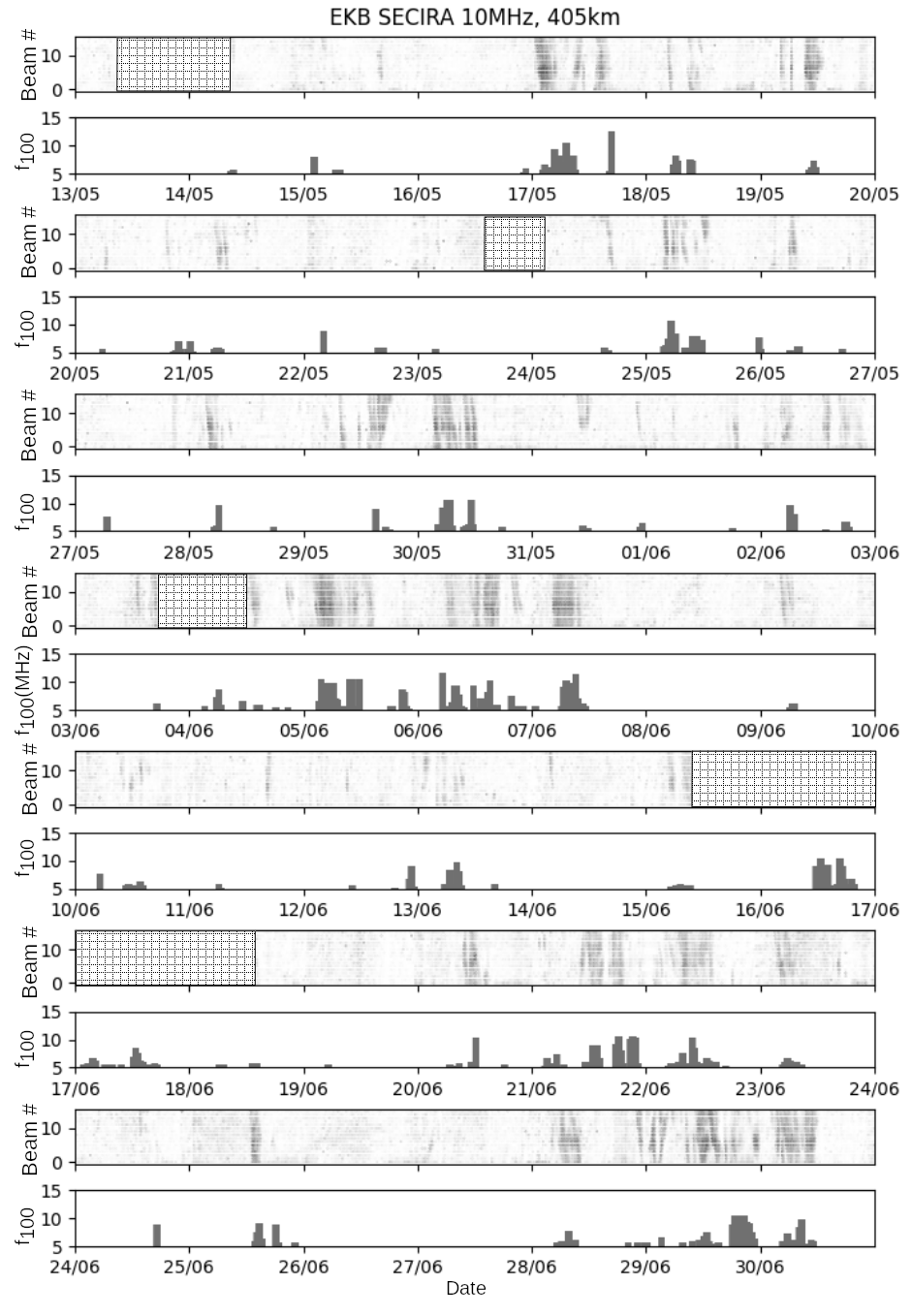}

\caption{Simultaneous observations of the critical frequency of the bottom side
sporadic E-layer $f_{100}$ at the Arti ionosonde and the scattered
signal power $P0$ at the EKB radar at a distance of 405 km from the
radar as a function of the radar sounding azimuth (beam) and time.
The grid marks periods when the radar was out of service.}
\label{fig:405km-cmp}
\end{figure}

Fig.\ref{fig:405km-cmp} shows a comparison of the effects at the
Arti ionosonde and at the EKB radar during the period 13 May - 30
June at range of 405 km, at which, according to Fig.\ref{fig:time_season_cmp}G,
the most powerful and highly correlated effect between the instruments
is observed. During the observations, the radar was sometimes out
of operation due to technical reasons, these areas are highlighted
in Fig.\ref{fig:405km-cmp} by a grid. The figure shows that the scattered
signal power $P0$ and the critical frequency $f_{100}$ of the sporadic
layer bottom side often occur at close moments in time. The figure also shows
that areas with high scattered signal power sometimes (e.g. 17/05,
30/05, 06/06, 21/06, 23/06, 28/06) have an inclined front - the time
of their occurrence depends on the azimuth (radar beam number). The changes
in the front's shape suggest that the boundary of the region containing
the scattering irregularities may change its location. The correlation
of observations from both instruments suggests that the scattered
signals observed by the radar as near range scattering (at ranges
of 180-500 km) and by the ionosonde as the bottom of the sporadic
E-layer (from 80 to 100 km) have the same physical cause.

\begin{figure}
\includegraphics[scale=0.4]{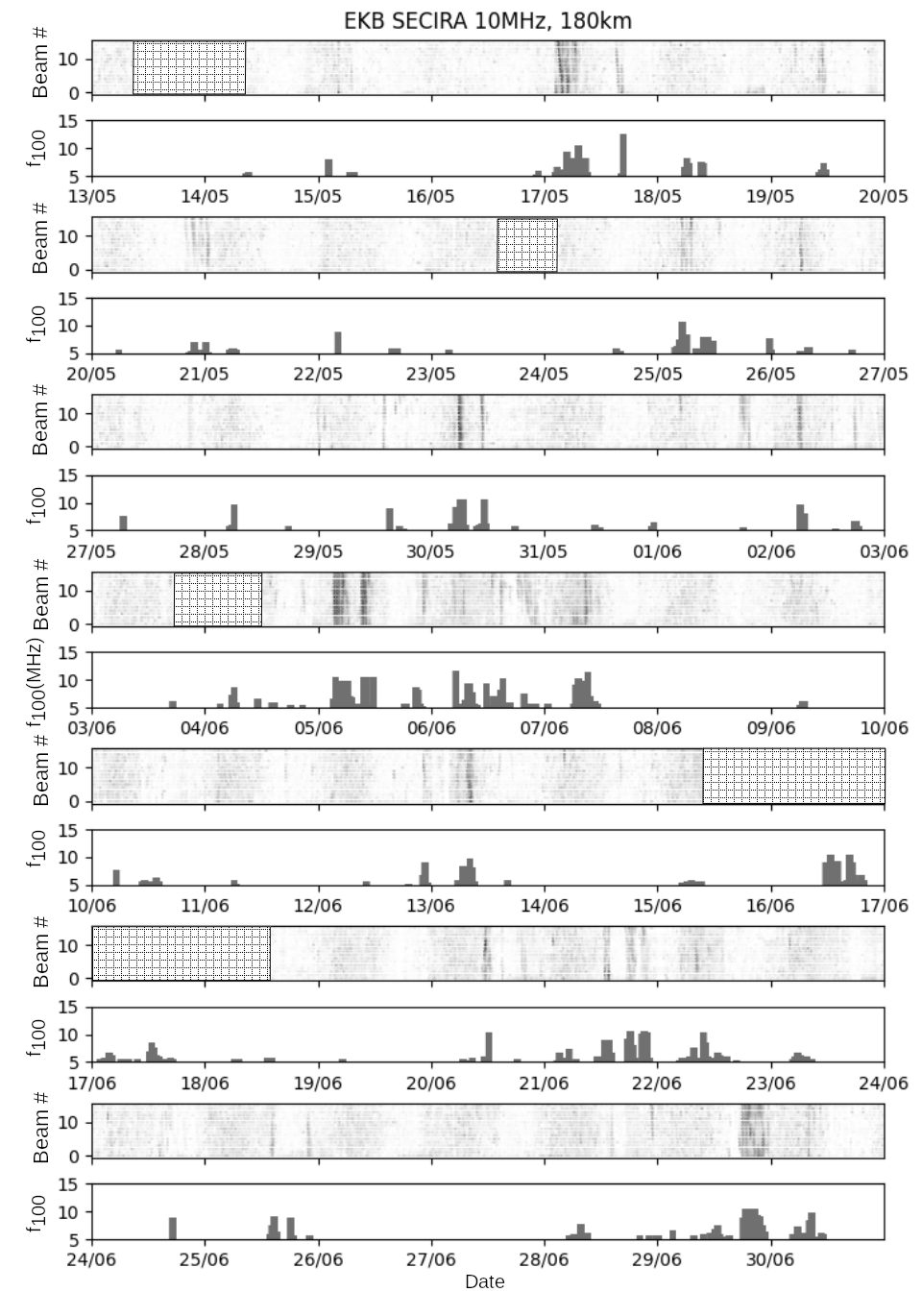}
\caption{Simultaneous observations of the critical frequency of the bottom side
sporadic E-layer $f_{100}$ at the Arti ionosonde and the scattered
signal power $P0$ at the EKB radar at a distance of 180 km from the
radar as a function of the radar sounding azimuth (beam) and time.
The grid marks periods when the radar was out of service.}
\label{fig:180km-cmp}
\end{figure}

Fig.\ref{fig:180km-cmp} shows the same comparison of radar data at range 180km with $f_{100}$.
Comparison of Fig.\ref{fig:405km-cmp},\ref{fig:180km-cmp} shows, that in the significant part 
of the cases the scattered signals at 405 and 180 km are observed at all the azimuths, 
and in some cases they are observed in several azimuths only.

\begin{figure}
\includegraphics[scale=0.7]{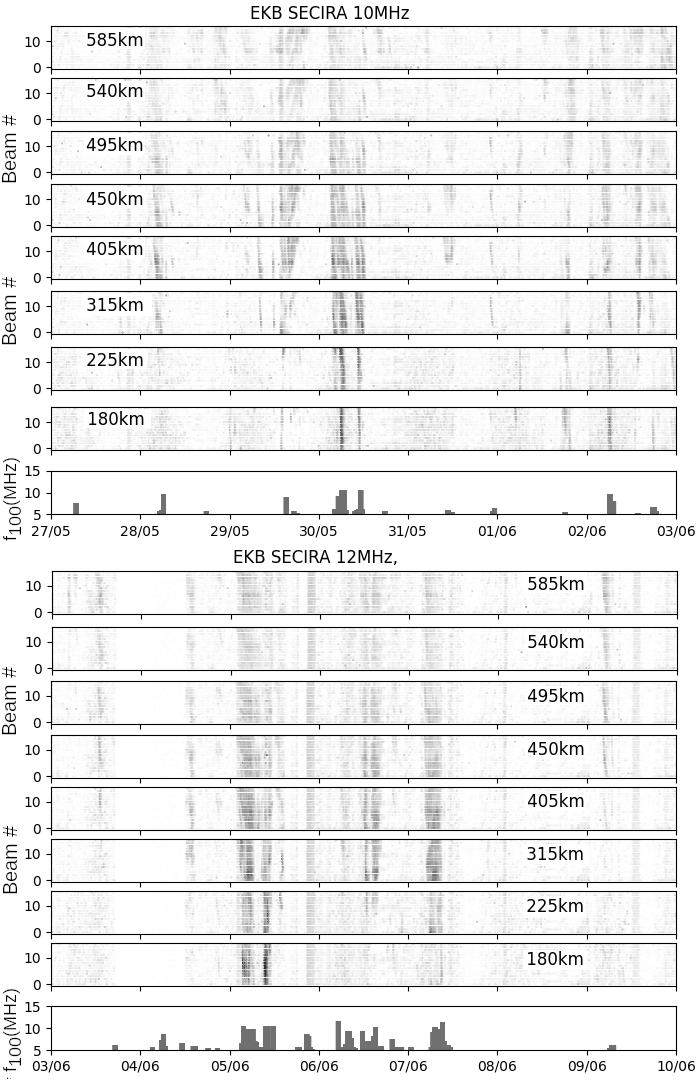}

\caption{Simultaneous observations of the scattered signal power $P0$ by the
EKB radar at different distances from the radar (as a function of
the observation azimuth (beam) on the radar) and the critical frequency
$f_{100}$ of the bottom side sporadic E-layer by the Arti ionosonde.}
\label{fig:allrange-cmp}
\end{figure}

Fig.\ref{fig:allrange-cmp} shows power dependence of $P0$ on the radar range.
At ranges above 500 km, as shown in Fig.\ref{fig:allrange-cmp}, the
effect becomes difficult to detect - the scattered signal itself weakens,
and numerous other sources of scattered signals arise. It should be
noted that observations show the effect to be non-deterministic: sometimes
radar echoes occur in the absence of powerful $f_{100}$, 
while other times powerful $f_{100}$ do not
produce a powerful echo. Thus, it appears there is not a deterministic
relationship between the effects, but rather a same cause for both
effects, which is observed differently in vertical (ionosonde) and
oblique (radar) observations.

The comparison of the different ranges shows, that the signals 
at ranges 180-250 km and at 400-500km have different duration:
at near ranges they are shorter. The range, where the duration 
changes, is not static position, but depends on the time.

\begin{figure}
\includegraphics[scale=0.4]{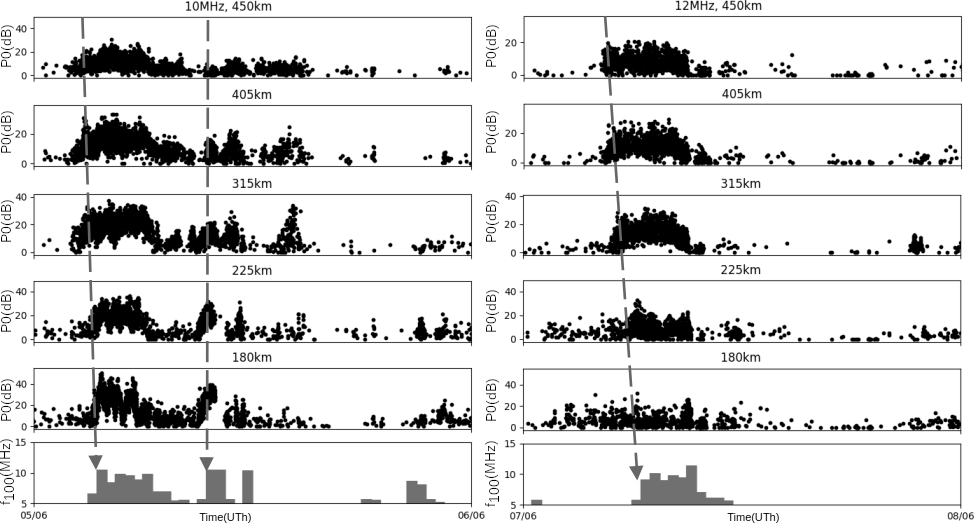}

\caption{Bottomside Es frequency $f_{100}$ measured by ionosonde and scattered
signal power $P0$ at various distances from the radar at 10 MHz on
June 5 and at 12 MHz on June 7. Radar data are collected for all radar
beams. The arrow shows the approximate correspondence between the
beginning of the effect at different distances from the radar.}
\label{fig:Es_delay}
\end{figure}

It can be concluded that observations of a powerful sporadic layer
($f_{100}>5MHz$) are often accompanied by an increase in the scattered
signal power $P0$ at radar ranges 180-500km, but with a certain delay depending
on the range. Fig.\ref{fig:Es_delay} demonstrates this correspondence
between observations in more detail.

The figure shows that the radio echo at shorter ranges is typically
shorter in duration than at longer ranges (Fig.\ref{fig:allrange-cmp}).
This may indicate that scattering conditions are easier to create
at longer ranges than at shorter ranges, which may support the interpretation
\citep{StMauriceHAIR-2019} of gradient-drift instability as the cause
of scattering at long ranges. 
Important to note that the two types of echo - 
at ranges 180-300km and 300-500km sometimes could be observed 
independently (Fig.\ref{fig:405km-cmp},\ref{fig:180km-cmp},\ref{fig:allrange-cmp}), 
which demonstrates their different physical nature.

It should be noted that if the effect were associated only with refraction
in a small, localized region at various angles, as for example in
\citep{Kunduri2023-yq}, then there would be no delay between observations
of the effect at different distances. Thus, the dependence of the
beginning of the effect on distance indicates a significant spatial
spread of the regions forming this scattering at different distances.

In addition, the question arises whether this effect is a spatial
movement of the scattering region, or whether it is changes of the
spatial conditions for generating the corresponding irregularities.
The comparison of the signals at fixed beam  is shown in Fig.\ref{fig:Es_delay}.

\begin{figure}
\includegraphics[scale=0.6]{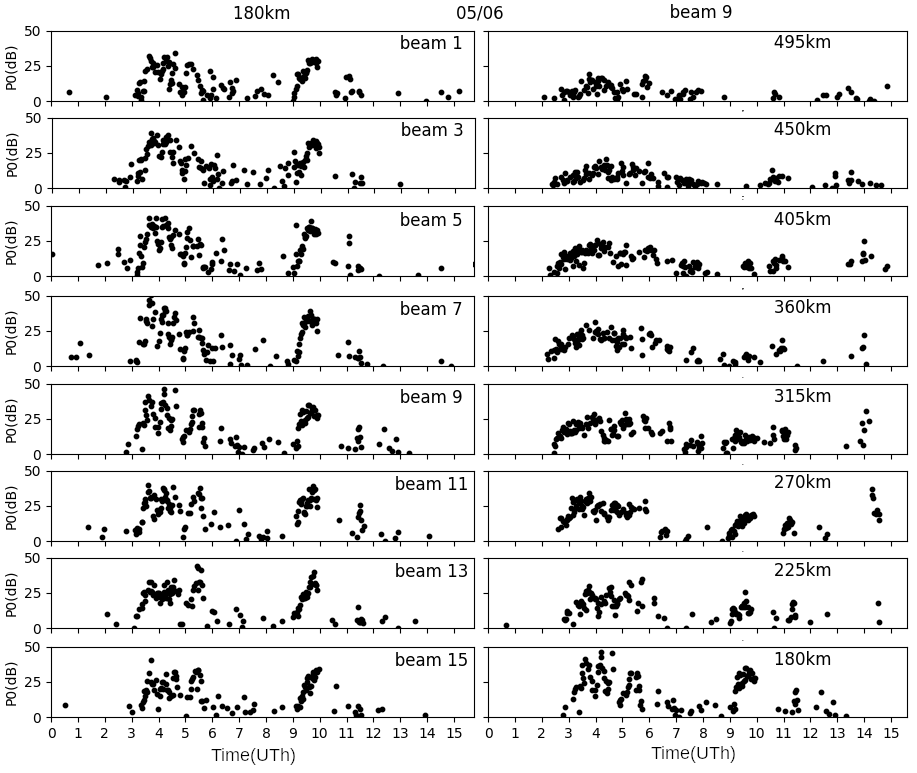}

\caption{Dependence of scattered power $P0$ at a fixed range 180 km depending
on the azimuth (left) and at a fixed azimuth (beam 9) depending on
the range (right).}

\label{fig:QPtime}
\end{figure}

It is also necessary to note the smooth transition between ranges,
but a significantly different temporal dynamics at different ranges: 
at short ranges (180-225km) in Fig.\ref{fig:Es_delay}
we can see quasi-periodic oscillations of scattered power, and clearly
visible at different beams, as shown in more detail in Fig.\ref{fig:QPtime}.
The modulation depth decreases with increasing radar range.

\section{Discussion}

Above, a comparison of the temporal dynamics of ionosonde and radar
data at fixed ranges for the period March-October 2024 was made.
It was shown that in the period May-June 2024, a good correlation
was observed between the EKB radar power observations and the maximum
frequency of the bottom side of sporadic E layer (80-100 km). In contrast
to the work \citep{Yakymenko2015-hx}, where statistics for sporadic
layers were presented up to 5.7 MHz, we analyzed only powerful bottom side
sporadic E layers with $f_{100}$ exceeding 5 MHz - the maximum of
the $f_{100}$ median, excluding regular E-layer effects.

\begin{figure}
\includegraphics[scale=0.4]{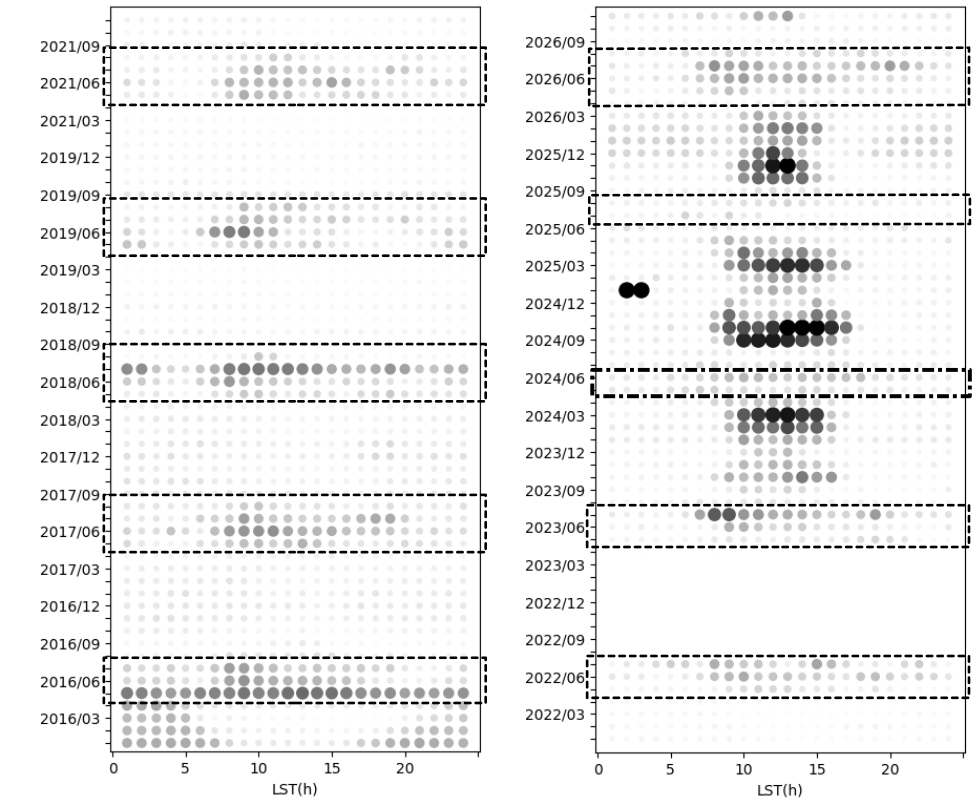}
\caption{Average monthly signal power $P0$ (above 0 dB) (left) at a range
360 km from the EKB radar over 10 years of observations at 10 MHz
sounding frequency. The dot-dashed line indicates the period studied
in this paper, the dashed line indicates this effect in other observation
years.}
\label{fig:10years}
\end{figure}

A important feature of the short-range summer radio echo is its weak
dependence on the level of solar (and geomagnetic) disturbances: Fig.\ref{fig:10years}
shows the average signal power (above 0 dB) at a range of 360 km from
the radar (where the meteor echo is very rare, and only the short-range
signals we are studying are present) over 10 years of EKB radar observations.
The figure shows that the summer maximum in average power is observed
regardless of the year of the solar cycle and is approximately the
same - concentrated in the May-July period, during daytime closer
to the first half of the day. The dotted line highlights the region
studied in this paper. It is clear from the figure that the observations
studied in the paper are not related to the storm of May 10-11, 2024,
and is a regular effect observed in May-July in every year of radar
observations.

The figure shows that at the solar cycle maximum (2024-2025), an even
more powerful spring and autumn echo arises at these distances, 
weakening the effect of the summer power increase and apparently associated
with the propagation of high-latitude irregularities into mid-latitudes
during powerful geomagnetic disturbances. This spring-autumn echo
is also visible in Fig.\ref{fig:EKB-P0}, but its analysis is beyond
the scope of this paper. 

The analysis of the experiment shows that in the summertime (May-August
2024) there is a relationship between the power of the scattered signal
received at the radar and the characteristics of the bottom side of
the sporadic E-layer according to the ionosonde data (Fig.\ref{fig:405km-cmp}-\ref{fig:allrange-cmp}),
and sometimes there is a delay between these observations (Fig.\ref{fig:Es_delay}).

From the above analysis, it can be concluded that, in most cases,
the bottom side of the sporadic E-layer is sufficient to explain the
EKB radar summertime scattered signal power at ranges less than 500km. This
part of the sporadic E-layer is poorly studied, appears most frequently
in summer, and could be associated with solar ionization of the underlying
mesospheric layer of metallic atoms \citep{Haldoupis_metallic_2023},
but not with traditional wind shear mechanism.

The results suggest that the observed delay in scattered signals with
radar range is related to the scattering spatial locations. However,
the power dynamics is not similar at different ranges,
so another, more correct interpretation is that the conditions for
generating scattering irregularities depends on geographic location
of the scattering point. At higher latitudes (corresponding to greater
ranges from the EKB radar), small-scale irregularities are generated
at lower electron densities in the bottom side Es layer. In terms of
GDI instability \citep{StMauriceHAIR-2019}, this can be explained
by an increase in the background electric field with increasing geomagnetic
latitude, intensifying the generation of GDI instability.

\begin{figure}
\includegraphics[scale=0.4]{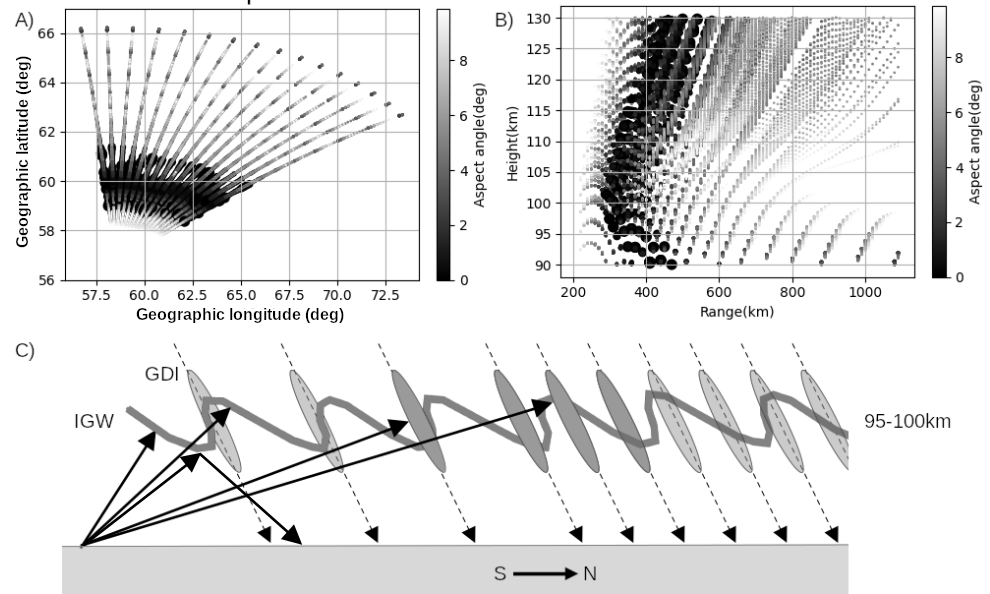}

\caption{Areas of aspect scattering with a magnetic field, according to the
IGRF model, taking into account small ionospheric refraction according
to the IRI-2020 model over the radar field of view in geographic coordinates
(A) and as function of scattering height and radar range (B). C) -
a possible explanation for the observed summertime short-range radio
echo at the EKB radar.}
\label{fig:Aspect}
\end{figure}

Fig.\ref{fig:Aspect}A-B show the aspect scattering regions (where
the sounding radiowave is nearly perpendicular to the Earth's magnetic
field) with the magnetic field according to the international reference
magnetic field model IGRF in this experiment, which corresponds
well with the modeling results shown in \citep{Kunduri2023-yq} for
midlatitude BKS SuperDARN radar. Refraction in the bottom side of the
ionosphere was taken into account using the IRI-2020 model.
Fig.\ref{fig:Aspect}B shows that the aspect scattering regions
are observed in the range of 300-500 km, which can explain the observed
data at ranges above 300 km, but cannot explain the scattered signals
at ranges of 180-300 km. Fig.\ref{fig:Aspect}A shows that the
aspect conditions are observed over the whole radar's field of view.

Thus, one possible explanation at ranges 300-500km where the scattering
aspect conditions to the Earth's magnetic field are satisfied is Bragg
scattering by secondary gradient-drift instability \citep{StMauriceHAIR-2019},
formed under the influence of electron density gradients and background
electric fields at the heights below 100km. 
This hypothesis explains scattering well at ranges
above 300 km in summertime, but fails to explain it at shorter ranges, where the
aspect conditions are not met.

A common assumption is to interpret scattering at short
ranges (\textless 300 km) as scattering by meteor trails. 
It should be spatially fragmentary, that contradicts with observations (Fig.\ref{fig:180km-cmp})
- the are most frequently observed at most azimuths at the same time.
Also  at long ranges from the radar, the
similar echoes are observed approximately half an hour earlier than
at short ranges (Fig.\ref{fig:QPtime} on the left), so the short
range echoes cannot be caused by meteors. 

This suggests that the source of both types of echoes
at ranges less than 500km is global, affecting simultaneously over
a large area. Furthermore, significant quasi-periodic variations in
power are observed (Fig.\ref{fig:QPtime} on the right), indicating
a significant influence of wave or quasi-periodic processes with long
wavelengths on the received signal (sources of signals at different
beams are spatially separated by tens of kilometers).

There are two possible explanations, not related with scattering 
from irregularities at ranges 180-300km.
The first explanation is groundscatter at sporadic E \citep{Kunduri2023-yq}, 
that satisfy 
the azimuthal dependence of the echo - it is frequently observed 
at all the azimuths (Fig.\ref{fig:180km-cmp}). This requires large enough 
plasma frequency, and could be provided by two mechanisms - reflection 
(when plasma frequency is higher than sounding frequency corrected to the elevation angle)
or Fresnel reflection (when  plasma frequency is lower than this frequency).

Another possible explanation for the scattering at ranges 180-300 km is
the presence of large-scale and small-scale irregularities in the
lower part of the sporadic E-layer. Such irregularities can cause
deep fading of the signals with periods of the order of 1 hour and
do not have aspect properties with the Earth's magnetic field. A probable
mechanism is the passage of internal gravity waves (IGW) through Es, which
have similar characteristic periods \citep{Ogawa_2008_1hIGW}. Numerical
modeling made in \citep{Huang_96_GW_Es} showed that the passage of
IGWs in the sporadic E-layer leads to significant distortions of its
shape and the height of its maximum, causing a quasi-periodic tilt
of the sporadic layer up to angles of 45 degrees to the horizontal
and up to 45 degrees to the Earth's magnetic field. Such distortions
have vertical scale about 5-10 kilometers, and horizontal scale about
20-30 km, and can cause reflection and Fresnel reflection from the
sporadic layer: the radius of the Fresnel zone for radar at these
ranges is several kilometers. At the same time this IGW mechanism
can explain the wave-like fading of the scattered signal power at
ranges \textless 300 km. For $f_{100}>5MHz$ the Fresnel reflection 
would be significant enough (R \textgreater -10dB) to detect it by the radar.
This mechanism can explain rare observations of the signals, 
that are observed only on several azimuths only (Fig.\ref{fig:180km-cmp}).
It is important to note, that echo at 300-500km also sometimes have observations 
at several azimuths only (Fig.\ref{fig:405km-cmp}), so this effect could be related 
not with azimutal sensitivity of the Fresnel reflection at IGW-disturbed Es, 
but with fine spatial structure of Es layer with horizontal scales of tens kilometers.

An additional source of disturbances in the sporadic layer are Kelvin-Helmholtz
instabilities \citep{BERNHARDT2002}, observed down to meter scales
\citep{Valentine_2026}, which have a complex internal spatial structure
and therefore scattered signal depend on sounding frequency in a complex
manner \citep{Liu_2022SW_fine_structure}. Such irregularities can
additionally distort the shape of the sporadic layer, initially distorted
by the IGW. As an explanation for the echo at small ranges, Kelvin-Helmholtz
instabilities have already been mentioned in \citep{Ponomarenko_NRE_2016},
however, the altitude distortions created by them in the lower part
of the layer have a slope of no more than 10 degrees from the horizontal
and a scale of the order of fractions of a kilometer in height \citep{BERNHARDT2002,Valentine_2026}.
Therefore, with an initially horizontal sporadic layer, they can lead
to scattering only at small zenith angles close to vertical sounding,
as in \citep{Ponomarenko_NRE_2016}. At large zenith angles, as in
our experiment, their role will apparently be small. It should be
noted that in the \citep{Ponomarenko_NRE_2016} study, the radar was
turned into a special mode, which demonstrated that powerful irregularities
above the radar cause scattering at radar ranges 100-200 km and height 100km. Although
no comparison with ionosonde data was made, this provides indirect
confirmation that the nature of the scattering in the \citep{Ponomarenko_NRE_2016}
experiment may be related to a sporadic E-layer, which has a similar
appearance on ionosondes.

\section{Conclusion}

The paper presents a joint analysis of summertime short-range EKB
radar echo and the bottom side of sporadic E-layer based on ionosonde
data over the period March-October 2024. To describe the intensity
of the bottom side of the sporadic E-layer at altitudes of 80-100
km, a $f_{100}$ index was introduced for this altitude
range.

It is shown that in the period May-June 2024, a good correlation was
observed between the received signal power $P0$ at
the EKB radar and the $f_{100}$. The analysis shown that during the
period May 15 - June 30, 2024, the observations of scattered signal
power $P0$ at ranges \textless 500 km from the radar correlate with
observations of high $f_{100}$ \textgreater 5 MHz at the ionosonde.

The signals observed by the EKB radar at ranges up to 500 km are a
mixture of signals. At short ranges (up to 250-300 km), these signals
demonstrates deep fading over time and no aspect sensitivity to the
Earth's magnetic field, which allows to exclude scattering by magnetically
oriented irregularities. Their possible explanation is groundscatter after 
reflection in Es layer or Fresnel reflection
from sporadic E-layer in the presence of internal gravity waves \citep{Huang_96_GW_Es}
and Kelvin-Helmholtz instabilities \citep{Valentine_2026}. The second 
mechanism has not been considered
in the ionosphere due to the need for presence of multiscale variations
in the height of a sharp border between different media. The bottom side
of the sporadic E-layer has these properties in the presence of strong
IGW-induced vertical irregularities with a strong inclination. 
The observed power fading is can
be explained in terms of the aspect ratio conditions to the surface
of the disturbed Es, and due to the passage of the IGW, and can vary with
time and range.

At longer ranges (250-500 km), the signals do not demonstrate deep
fading in time (since their aspect characteristics are determined
not by the shape of the sporadic layer,
but by the inclination of the Earth's magnetic field) and arise in
the areas where the aspect scattering is allowed. Therefore they can
be interpreted as scattering by GDI-induced irregularities \citep{StMauriceHAIR-2019}.
Although this mechanism can operate anytime, in summertime the sporadic
layer has the lowest altitudes of approximately 95-100 km \citep{Haldoupis_metallic_2023},
and therefore the electron density gradients occur at altitudes with
the highest electric fields \citep{Kelley_1999_GDI}, favorable for
the development of GDI. The GDI-generated irregularities are elongated
with the Earth's magnetic field and cause aspect scattering. This
provides additional proof of the involvement of both the electric
field and electron density gradients to the formation of the observed
irregularities.

In the intermediate regions, we apparently have a mixture of these
signals. A general explanation for the signals received by the EKB
radar is shown in Fig.\ref{fig:Aspect}C.

Thus, one of the likely explanations for the summertime short-range
signals observed on the EKB radar may be the simultaneous existence
of several scattering mechanisms. At distances up to 300 km, this is 
groundscatter after Es layer reflection, and scattering
on a significantly curved surface of the sporadic E-layer bottom side,
disturbed by internal gravitational waves. At distances from 300 to
500 km, this is scattering on irregularities caused by gradient-drift
instability in the presence at altitudes of 90-100 km of electron
density gradients in the bottom side of the sporadic E-layer and weak
electric fields. The presence of an intense bottom side sporadic E-layer
at altitudes of 90-100 km is a prerequisite for the second mechanism.

Thus, to observe summertime scattering at the EKB SECIRA radar (and
potentially at all mid-latitude SuperDARN radars) at ranges up to
500 km, an intense sporadic E-layer at altitudes of 80-100 km, typical
of summer conditions, should exist. 
When conditions for GDI development are satisfied at
altitudes of 95-100 km, an aspect scattering is observed at ranges
of 300-500 km. The observation of very intensive sporadic E
layer is a rarer event than the generation of GDI (which only requires
gradients already existing in the sporadic E-layer and small electric
fields existing of altitudes of 95-100 km). Therefore the summertime
scattering at radar ranges 180-300 km is observed less frequently
than aspect scattering from GDI-induced irregularities at ranges of
300-500 km, which is consistent with the results of our experiment.

\section*{Acknowledgements}

The work of OB was financially supported by the Ministry of Science and Higher Education.
The results of EKB radar were obtained using the Core Shared Research Facility "Angara" 
of ISTP SB RAS (https://ckp-rf.ru/catalog/ckp/3056/).
The authors are grateful to I.G.Venevtsev for his technical support
of the Arti ionosonde, and to A.M. Balashov and E.V. Chebykina for
their technical support of the ionosonde experiments.

\bibliographystyle{apalike}


\end{document}